\documentclass[10pt,leqno]{amsart}
\usepackage{graphicx}
\usepackage{indentfirst,csquotes}
\usepackage{amsmath}
\usepackage{amsfonts,amssymb}

\usepackage{mathrsfs}

\usepackage{graphicx}

\usepackage{amssymb,amsthm,amsmath}
\usepackage{xcolor,paralist,hyperref,titlesec,fancyhdr,etoolbox}
\newtheorem{theorem}{Theorem}[]

\newtheorem{lemma}[theorem]{Lemma}

\newtheorem{corollary}[theorem]{Corollary}

\titleformat{\section}[display]{\normalfont\huge\bfseries\centering}{\centering\chaptertitlename\thechapter}{10pt}{\Large}
\titlespacing*{\section}{0pt}{0ex}{0ex}

\hypersetup{ colorlinks=true, linkcolor=black, filecolor=black, urlcolor=black }

\usepackage{lipsum}

\begin{document}
\title[Recurrent and Exact Formulas for Bhattacharyya Parameters]{Recurrent and Exact Formulas for Bhattacharyya Parameters of Coordinate Channels
of a Polar Code Constructed over a Memoryless BSC} 
\author{S.\,G.~Kolesnikov, V.\,M.~Leontiev}
\date{\today}
\address{Address}
\email{skolesnikov@sfu-kras.ru, v.m.leontiev@outlook.com}
\maketitle

\let\thefootnote\relax

\begin{abstract}
For a binary symmetric memoryless channel (BSC) with transition probability $p$, we consider the problem of finding
exact formulas for calculating the Bhattacharyya parameters of coordinate channels of a polar code with the Arikan kernel
that do not require an exponential number of addition operations. A recurrence formula is obtained relating the Bhattacharyya parameter of the $i$-th
coordinate channel of a polar code of length $N=2^n$ constructed over a memoryless BSC with transition probability $p$
to the Bhattacharyya parameter of the $i$-th coordinate channel of a polar code of length $N/2^s$, $i\leqslant N/2^s$, constructed over a memoryless BSC
with transition probability $\frac12(1-(1-2p)^{2^s})$. For coordinate channels $i$, $i\leqslant N/2$,
polynomial formulas are found for calculating the Bhattacharyya parameter in terms of the number of vectors
of fixed Hamming weight. Two series of exact formulas are constructed for $i=2^m\pm1$, $m=1,\ldots,n-1$, requiring
at most $N$ addition operations. For subspaces generated by rows of the polarization matrix, bases are constructed
on which the Hamming weight function is additive or close to additive.
\end{abstract} 

\bigskip

\begin{flushleft}
{\bf\Large 1. Introcduction}	
\end{flushleft}

\bigskip

Denote by $W$ a binary symmetric memoryless channel with input alphabet $X=\{0,1\}$, output alphabet
$Y=\{0,1\}$ and transition (error) probability equal to $p$. To determine the positions of information and frozen bits in the codeword,
as well as to estimate the block error probability of a polar code of length $N=2^n$, $n\in\mathbb{N}$, the
Bhattacharyya parameters of coordinate channels
$W_N^{(i)} : X \rightarrow Y^N \times X^{i-1}$, $i$, $1 \leqslant i \leqslant N$,
with transition probabilities
$$
W_N^{(i)}(y,u' \,|\, u_i)=\frac{1}{2^{N-1}}\sum_{u'' \in X^{N-i}}W^N(y \,|\, uG_N),
$$
are used, where $y \in Y^N$, $u' \in X^{i-1}$, $u_i\in X,$ $u=u'u_iu''$ is the concatenation of vectors
$u', (u_i), u''$; $G_N$ is the polarization matrix of the polar code with the Arikan kernel
$\begin{pmatrix} 1 & 0 \\ 1 & 1 \\\end{pmatrix},$ and
$$
W^N((y_1,\ldots,y_N)\mid (x_1,\ldots,x_N))=W(y_1\mid x_1)\cdot\ldots\cdot W(y_N\mid x_N).
$$
According to the definition, the Bhattacharyya parameter of the coordinate channel $W_N^{(i)}$ is expressed by the formula
$$
Z\left(W_N^{(i)}\right)= \sum_{y \in Y^N}\sum_{u' \in X^{i-1}} \sqrt{W_N^{(i)}(y,u' \,|\, 0)\ W_N^{(i)}(y,u' \,|\, 1)},
$$
which requires $2^{2N}$ addition operations. Simplified in [1] to the form
\begin{equation*}
Z\left(W_N^{(i)}\right)= 2^{N-1}\sum_{y \in L} \sqrt{W_N^{(i)}(y,(0,\ldots,0) \,|\, 0)\ W_N^{(i)}(y,(0,\ldots,0) \,|\, 1)},
\end{equation*}
where $L$ is a subset of $Y^N$ of cardinality $2^i$, it still requires an exponential number of operations. Various
approaches to estimating and approximately calculating Bhattacharyya parameters and related parameters can be found
in [2],[3]. In [4] the authors
established the following equality
$$
Z\left(W_{2^n}^{(i)}\right)=2\sum\limits_{z \in \mathcal{Z}^{(n)}_{i-1}}
                           \sqrt{F^{(0)}_{n,i,z}(p)\ F^{(1)}_{n,i,z}(p)},
$$
where
$$
F^{(j)}_{n,i,z}(p)=\sum\limits_{u\in z\oplus jg^{(n)}_i\oplus\mathcal{U}^{(n)}_{i+1}} p^{\omega(u)}(1-p)^{2^n-\omega(u)}=\sum\limits_{k=0}^{2^n} f_{n,i,z}^{(j)}(k)\cdot p^{k}(1-p)^{2^n-k},
\quad j=0,1.
$$
Here $\omega(u)$ is the Hamming weight of the vector $u$ (the sum of coordinates of $u$); $\oplus$ is the operation
of coordinate-wise addition of vectors modulo 2; the subspaces $\mathcal{Z}^{(n)}_{i-1}$ and
$\mathcal{U}^{(n)}_{i+1}$ are generated, respectively, by the first $i-1$ and last $2^n-i$ rows of the
polarization matrix $G_{2^n}$ of the polar code; $g^{(n)}_i$ is the $i$-th row of the matrix $G_{2^n}$; $f_{n,i,z}^{(j)}(k)$ is the number of vectors of weight $k$ in the set $z\oplus jg^{(n)}_i\oplus\mathcal{U}^{(n)}_{i+1}$.
By definition we set $\mathcal{Z}^{(n)}_0=\mathcal{U}^{(n)}_{2^n+1}=\{0\}.$

As can be seen from the formula, when the number of vectors of each weight in the sets
$z\oplus jg^{(n)}_i\oplus\mathcal{U}^{(n)}_{i+1}$ is known, the expression for $F^{(j)}_{n,i,z}(p)$
can be simplified to a sum of $2^n$ terms. The following theorem shows that
it is sufficient to be able to count the number of vectors of fixed weight in the subsets
$z'\oplus jg^{(n-1)}_i\oplus\mathcal{U}^{(n-1)}_{i+1},$ where $z'$ is obtained from $z$ by deleting
coordinates with even numbers, which contain $2^{2^{n-1}}$ fewer vectors.

\begin{theorem}\label{th1}
	Let $n\in \mathbb{N}$. Fix the number $i,$ $1\leqslant i\leqslant2^{n-1}$, of a coordinate channel and
	a vector $z\in\mathcal{Z}^{(n)}_{i-1}$.
	Then for $j=0,1$ the equality
	$$
	F^{(j)}_{n,i,z}(p)=\sum_{k=0}^{2^{n-1}} f^{(j)}_{n-1,i,z'}(k) q^k(1-q)^{2^{n-1}-k},
	$$
	holds, where $q=2p-2p^2$, and the vector $z'$ is the result of deleting coordinates with even numbers from the vector $z$.
	For the coefficients $f^{(j)}_{n,2s,z}(k)$, $1 \leqslant s \leqslant 2^{n-1}$, the recurrence formula
	$$
	f^{(j)}_{n,2s,z}(k)=\sum_{k'+k''=k} f^{(j)}_{n-1,s,z'}(k')\,f^{(j)}_{n-1,s,z''}(k''),
	$$
	holds, where $z$ is the result of concatenating the vectors $z'$ and $z''$.
\end{theorem}

The products $F^{(0)}_{n,i,z}(p)F^{(1)}_{n,i,z}(p)$ for different $z$ may coincide as polynomials in $p.$ For example,
when $i=2^m+1$ they depend only on the weights of the vectors $z.$ Therefore we can partition the subspace
$\mathcal{Z}^{(n)}_{i-1}$ into disjoint subsets of vectors by including in a fixed subset those vectors
for which the products $F^{(0)}_{n,i,z}(p)F^{(1)}_{n,i,z}(p)$ are equal as polynomials in $p.$ Then, denoting by $m_i$
the number of distinct such subsets, and by $z_1,\ldots,z_{m_i}$ and $h_1,\ldots,h_{m_i}$, respectively, their
representatives and cardinalities, we obtain

\begin{corollary}\label{cor1}
Let $n,i\in \mathbb{N}$ and $i\leqslant 2^{n-1}.$ Then
$$
Z\left(W_{2^n}^{(i)}\right)=
$$
$$
=\sum_{r=1}^{m_i} 2h_r \sqrt{
          \left[\sum_{k=0}^{2^{n-1}} f^{(0)}_{n-1,i,z'_r}(k) q^k(1-q)^{2^{n-1}-k}\right]
					\cdot
					\left[\sum_{k=0}^{2^{n-1}} f^{(1)}_{n-1,i,z'_r}(k) q^k(1-q)^{2^{n-1}-k}\right]}.
$$
Here, as above, $z_r'$ is obtained from $z_r$ by deleting coordinates with even numbers.
\end{corollary}

For channels other than the symmetric one, for example, for the erasure channel, recurrence formulas for calculating
Bhattacharyya parameters are known. For the binary symmetric channel there is also a recurrence formula allowing
descent for even-numbered coordinate channels
$$
Z\left(W_{2^{n+1}}^{(2i)}\right)=\left(Z\left(W_{2^n}^{(i)}\right)\right)^2.
$$
In the present work a recurrence formula is obtained for an arbitrary number $i\leqslant 2^{n-1}.$ Its unusual feature is that under descent we pass to a coordinate channel of a polar code constructed over a memoryless BSC but with a different transition probability.
In this connection we introduce the notation $W_{2^n}^{(i)}[p],$ where the probability $p$ indicated in square brackets equals
the transition probability of the original channel $W$.

\begin{theorem}\label{th2}
Let $n,i,s\in \mathbb N$ and $i\leqslant 2^{n-s}$. Then the equality
\begin{equation*}
Z\left(W_{2^n}^{(i)}[p]\right)=Z\left(W_{2^{n-s}}^{(i)}\left[\frac12(1-(1-2p)^{2^{s}})\right]\right).
\end{equation*}
holds.
\end{theorem}

The following statement shows the invertibility of the formulas, which is verified by direct substitution.
\begin{corollary}\label{cor2}
Let $n,i,s\in \mathbb{N}$ and $i \leqslant 2^n.$ Then
$$
Z\left(W_{2^n}^{(i)}[p]\right)=Z\left(W_{2^{n+s}}^{(i)}\left[\frac12(1-\sqrt[2^s]{1-2p})\right]\right).
$$
Here a complex-valued root is considered, whose particular value can be chosen arbitrarily.
\end{corollary}

We call a basis of a subspace additive if $w(e_i\oplus e_j)=w(e_i)+w(e_j)$ for any pair $e_i$ and $e_j$
of basis vectors. Using the additive bases of the subspaces $\mathcal{Z}^{(n)}_i$
and partially for $\mathcal{U}^{(n)}_i,$ found in Section 2, as well as results on the location of ones in a fixed row of the
polarization matrix, for two series of coordinate channels we succeeded in obtaining short exact formulas for
their Bhattacharyya parameters.

\begin{theorem} \label{th3}
For any $n,m\in\mathbb{N}$ such that $n>m,$ the equalities
\begin{gather*}
Z(W_{2^n}^{(2^m+1)}) =
1 - A^{2^m}+\sqrt{A^{2^{m+1}}-(1-2A)^{2^m}},\\[3mm]
Z\left(W_{2^n}^{(2^m-1)}\right)=2(A(1-A))^{2^{m-2}}\sum\limits_{i,j=0}^{2^{m-1}-1}\binom{2^{m-1}-1}{i} \binom{2^{m-1}-1}{j}
		\sqrt{T(i)+T(j)}.
\end{gather*}
hold. Here $T(k)=A^{2^m-2k}(1-A)^{2k}+A^{2k}(1-A)^{2^m-2k}$, $A=\frac12(1+(1-2p)^{2^{n-m}})$.
\end{theorem}

One of the main tools that we use to obtain formulas and construct additive bases
is the following theorem proved by the authors in [4].

\begin{theorem}\label{th4}
For any $n \in \mathbb{N}$, $i \in \{1,\ldots,2^{n-1}\}$, the row with number $2i$ of the matrix $G_{2^n}$ is the row with number $i$ of the matrix $G_{2^{n-1}}$ repeated
twice, and the row with number $2i-1$ of the matrix $G_{2^n}$ is the row with
number $i$ of the matrix $G_{2^{n-1}}$ supplemented on the right by $2^{n-1}$ zeros.
\end{theorem}

\bigskip

\begin{flushleft}
{\bf\Large 2. On bases of subspaces generated by rows of the polarization matrix}	
\end{flushleft}

\bigskip

\textit{On bases of the subspaces $\mathcal{Z}^{(n)}_i$.} In each of the spaces $\mathbb{Z}_2^{2^n},$ $n=1,2,\ldots,$
we define two sequences of vectors
$\epsilon_1^{(n)},$ $\ldots,\epsilon_{2^{n-1}}^{(n)}$
and
$\bar{\epsilon}_1^{(n)},$ $\ldots,\bar{\epsilon}_{2^{n-1}}^{(n)}.$
We set $\epsilon_1^{(1)}=(1,0)$ and $\bar{\epsilon}_1^{(1)}=(1,1).$
If the sequences
$\epsilon_1^{(n-1)},\ldots,\epsilon_{2^{n-2}}^{(n-1)}$
and
$\bar{\epsilon}_1^{(n-1)},\ldots,$ $\bar{\epsilon}_{2^{n-2}}^{(n-1)}$ for
$n\geqslant 2$ have already been constructed in the subspace $\mathbb{Z}_2^{2^{n-1}}$, then we set
$$
\epsilon_{2j-1}^{(n)}=(\epsilon_j^{(n-1)},o_{2^{n-1}}),
\quad
\epsilon_{2j}^{(n)}=(o_{2^{n-1}},\epsilon_j^{(n-1)}),\qquad j=1,\ldots,2^{n-2},
$$
and
$$
\bar{\epsilon}_{2j-1}^{(n)}=(\bar{\epsilon}_j^{(n-1)},o_{2^{n-1}}),
\quad
\bar{\epsilon}_{2j}^{(n)}=(o_{2^{n-1}},\bar{\epsilon}_j^{(n-1)}),\qquad j=1,\ldots,2^{n-2},
$$
where $o_{2^{n-1}}$ is the zero vector of dimension $2^{n-1}$.

Further, by $\mathcal{Z}^{(n)}_{i,j},$ $1\leqslant i\leqslant j\leqslant 2^n,$ we denote the subspace
generated by the rows of the matrix $G_{2^n}$ with numbers $i,\ldots,j.$ The following is valid.

\begin{lemma}\label{l1}
For any $n,i\in \mathbb{N}$ such that $1\leqslant i\leqslant 2^{n-1},$ we have
\begin{equation*}
\mathcal{Z}_i^{(n)}=\langle \epsilon_1^{(n)},\ldots,\epsilon_{i}^{(n)}\rangle,
\qquad
\mathcal{Z}_{2^{n-1}+1,2^{n-1}+i}^{(n)}=\langle \bar{\epsilon}_1^{(n)},\ldots,\bar{\epsilon}_{i}^{(n)}\rangle.
\end{equation*}
\end{lemma}

\begin{proof}
Both equalities are proved analogously by induction on $n.$ Let us prove the first of them.
When $n=1,$ we have $i=1$ and $g^{(1)}_1=\epsilon_1^{(1)}.$ Let $n\geqslant 2$ and $i\in\{1,\ldots,2^{n-1}\}.$

\textit{Case 1.} $i=2k$ is even. By Theorem~\ref{th4} we have
\begin{align*}
\mathcal{Z}^{(n)}_{2k} &=
\langle (g_1^{(n-1)},o_{2^{n-1}}),(g_1^{(n-1)},g_1^{(n-1)}),\ldots,
        (g_k^{(n-1)},o_{2^{n-1}}),(g_k^{(n-1)},g_k^{(n-1)})\rangle\\
&=\langle (g_1^{(n-1)},o_{2^{n-1}}),\ldots,(g_k^{(n-1)},o_{2^{n-1}}),
        (o_{2^{n-1}},g_1^{(n-1)}),\ldots,(o_{2^{n-1}},g_k^{(n-1)})\rangle.
\end{align*}
By the induction hypothesis
$\langle g_1^{(n-1)},\ldots,g_k^{(n-1)}\rangle=
\langle\epsilon_1^{(n-1)},\ldots,\epsilon_k^{(n-1)}\rangle,$
therefore
$$
\mathcal{Z}^{(n)}_{2k}=
\langle (\epsilon_j^{(n-1)},o_{2^{n-1}}),(o_{2^{n-1}},\epsilon_j^{(n-1)})\mid j=1,\ldots,k\rangle=
\langle \epsilon_1^{(n)},\ldots,\epsilon_{2k}^{(n)}\rangle.
$$

\textit{Case 2.} $i=2k+1$ is odd. We have
\begin{align*}
\mathcal{Z}^{(n)}_{2k}
&=\langle (g_1^{(n-1)},o_{2^{n-1}}),\ldots,(g_{k+1}^{(n-1)},o_{2^{n-1}}),
        (o_{2^{n-1}},g_1^{(n-1)}),\ldots,(o_{2^{n-1}},g_k^{(n-1)})\rangle\\
&=\langle (\epsilon_1^{(n-1)},o_{2^{n-1}}),\ldots,(\epsilon_{k+1}^{(n-1)},o_{2^{n-1}}),
        (o_{2^{n-1}},\epsilon_1^{(n-1)}),\ldots,(o_{2^{n-1}},\epsilon_k^{(n-1)})\rangle\\
&=\langle \epsilon_1^{(n)},\ldots,\epsilon_{2k}^{(n)},\epsilon_{2k+1}^{(n)}\rangle.
\end{align*}
\end{proof}

From the proved lemma it follows that in the subspace $\mathcal{Z}^{(n)}_i$ one can choose a basis
consisting of vectors with a single nonzero coordinate. Below, a correspondence is established
between the vectors $\epsilon_i^{(n)}$ and $2^n$-dimensional vectors $e^{(n)}_j$ with one in the $j$-th
coordinate and zeros elsewhere. To this end, for each natural number $n$
we define a permutation $\alpha_{(n)}$ of the numbers $\{1,\ldots,2^{n-1}\},$ assuming $\alpha_{(1)}=(1),$
$\alpha_{(2)}=(1,2)$ and, if the permutation
$\alpha_{(n-1)}=(\alpha^{(n-1)}_1,\ldots,\alpha^{(n-1)}_{2^{n-2}}),$ $n>1,$
has already been defined, then we set
$\alpha_{(n)}=(\alpha^{(n)}_1,\ldots,\alpha^{(n)}_{2^{n-1}}),$ where
\begin{equation}\label{for1}
\alpha^{(n)}_{2j-1}=\alpha^{(n-1)}_{j},\quad \alpha^{(n)}_{2j}=\alpha^{(n-1)}_{j}+2^{n-2},
\qquad j=1,\ldots,2^{n-2}.
\end{equation}
Denote by $\pi_n,$ $n=1,2,\ldots,$ the permutation
$$
\pi_n=\left(\begin{array}{cccc}
\alpha^{(n)}_1 & \alpha^{(n)}_2 & \ldots & \alpha^{(n)}_{2^{n-1}}\\
 1             & 2              & \ldots & 2^{n-1}               \\
\end{array}\right).
$$
From Lemma~1 and the definition of the permutation $\pi_n$, by induction on $i$ for fixed $n$, we obtain

\begin{theorem}\label{th5}
For any $n,i\in \mathbb{N}$ such that $1\leqslant i\leqslant 2^{n-1},$ we have
\begin{equation*}
 \mathcal{Z}_i^{(n)}=\left\{ \sum_{j=1}^i z_j e^{(n)}_{2\pi_n(j)-1} \mid z_1,\ldots,z_i\in\mathbb{Z}_2\right\},
\end{equation*}
\begin{equation*}
\mathcal{Z}_{2^{n-1}+1,2^{n-1}+i}^{(n)}=
\left\{\sum_{j=1}^i z_j \left(e^{(n)}_{2\pi_n(j)-1}+e^{(n)}_{2\pi_n(j)}\right)
\mid z_1,\ldots,z_i\in\mathbb{Z}_2\right\}.
\end{equation*}
\end{theorem}

{\sc Example 1.} Let $n,m\in \mathbb{N}$ and $n\geqslant3,$ $2\leqslant m\leqslant n-1.$ Set $k=2^{n-m}-1$
and $l=2^{m-1}.$
Then
$$
 \mathcal{Z}_{2^m-2}^{(n)}=
\left\{ (z_1,o_k,\ldots,z_{l-1},o_k,o_{k+1},
          z_{l+1},o_k,\ldots,z_{2^m-1},o_k,o_{k+1})\mid z_1,\ldots,z_{2^m-1}\in\mathbb{Z}_2\right\}.
$$
In view of Theorem~\ref{th5} it suffices to establish the equalities
$$
\varepsilon^{(n)}_{2\pi_n(2^m-1)-1}=\varepsilon^{(n)}_{2^{n-1}-2^{n-m}+1},
\qquad
\varepsilon^{(n)}_{2\pi_n(2^m)}=\varepsilon^{(n)}_{2^{n}-2^{n-m}+1},
$$
which are equivalent to the equalities
$$
\pi_n(2^m-1)=2^{n-2}-2^{n-m-1}+1,\qquad \pi_n(2^m)=2^{n-1}-2^{n-m-1}+1
$$
or
$$
\alpha^{(n)}_{2^{n-2}-2^{n-m-1}+1}=2^m-1,\qquad \alpha^{(n)}_{2^{n-1}-2^{n-m-1}+1}=2^m.
$$
Using formulas (\ref{for1}), we find
$$
\alpha^{(n)}_{2^{n-2}-2^{n-m-1}+1}=\ldots=\alpha^{(m+1)}_{2^{m-1}}=\ldots=\alpha^{(2)}_1+2+\ldots+2^{m-1}=2^m-1,
$$
$$
\alpha^{(n)}_{2^{n-1}-2^{n-m-1}+1}=\ldots=\alpha^{(m+1)}_{2^{m}}=\ldots=\alpha^{(1)}_1+1+\ldots+2^{m-1}=2^m.
$$

{\sc Example 2.} Let $n\in \mathbb{N}$ and $0\leqslant m\leqslant n-1.$ Then
$\{\pi_n(1),\ldots,\pi_n(2^m)\}=$ $\{1,1+2^{n-m},1+2\cdot2^{n-m},\ldots,1+(2^m-1)2^{n-m}\}$ and,
consequently,
$$
 \mathcal{Z}_{2^m}^{(n)}=
 \left\{ (z_1,o_{2^{n-m}-1},\ldots,z_{2^m},o_{2^{n-m}-1})\mid z_1,\ldots,z_{2^m}\in\mathbb{Z}_2\right\}.
$$

\textit{On bases of the subspaces $\mathcal{U}^{(n)}_i$.} The recurrence relations from Theorem~\ref{th2}
allow us to reduce the calculation of Bhattacharyya parameters to the case when the channel number is less than half the dimension
of the polarization matrix; therefore, below we mainly study precisely these.

\begin{lemma}\label{lem2}
Let $n\in\mathbb{N}.$ Then
$$
\mathcal{U}^{(n)}_{2^{n-1}+1}= \{(u_1,u_1,u_2,u_2,\ldots,u_{2^{n-1}},u_{2^{n-1}}) \mid u_1,\ldots,u_{2^{n-1}}\in\mathbb{Z}_2\}.
$$
\end{lemma}

\begin{proof}
Follows from the second equality of Theorem~\ref{th5} and the obvious equality
$\{2,4,6,\ldots,2^n\}=\{2\pi_n(1),2\pi_n(2),\ldots,2\pi_n(2^{n-1})\}.$
\end{proof}

\begin{lemma}\label{lem3}
Let $n,m\in\mathbb{N}$ and $1\leqslant m\leqslant n-2.$ Then
$$
\mathcal{Z}^{(n)}_{2^m+1,2^{n-1}}=\bigoplus\limits_{j=m}^{n-2} \mathcal{Z}^{(n)}_{2^j+1,2^{j+1}},
$$
where for $j=1,\ldots,n-2$ we have ($k=2^{n-j-1}-1$)
$$
\mathcal{Z}^{(n)}_{2^j+1,2^{j+1}}=
 \{(z_1^{(j)},o_k,z_1^{(j)},o_k\ldots,z_{2^j}^{(j)},o_k,z_{2^j}^{(j)},o_k)
 \mid z_1^{(j)},\ldots,z_{2^j}^{(j)}\in\mathbb{Z}_2\}.
$$
\end{lemma}

\begin{proof}
The first equality follows from the linear independence of the rows of the polarization matrix.
Let us prove the second relation.

\textit{Case 1:} $j=1,$ $n$ is arbitrary. By Theorem~\ref{th4}
$$
\mathcal{Z}^{(n)}_{3,4}=\langle g^{(n)}_3, g_4^{(n)} \rangle=
$$
\vskip-8mm
\begin{align*}
&=\langle (1,o_{2^{n-2}-1},1,o_{2^{n-2}-1},o_{2^{n-1}}),(1,o_{2^{n-2}-1},1,o_{2^{n-2}-1},1,o_{2^{n-2}-1},1,o_{2^{n-2}-1})\rangle\\
&=\{(z_1^{(1)},o_{2^{n-2}-1},z_1^{(1)},o_{2^{n-2}-1},z_2^{(1)},o_{2^{n-2}-1},z_2^{(1)},o_{2^{n-2}-1})
 \mid z_1^{(1)},z_2^{(1)} \in\mathbb{Z}_2\}.
\end{align*}

\textit{Case 2:} $j>1,$ $n$ is arbitrary. By Theorem~\ref{th4}
$$
\mathcal{Z}^{(n)}_{2^j+1,2^{j+1}}=\langle g^{(n)}_{2^j+1},\ldots,g^{(n)}_{2^{j+1}} \rangle=
$$
\vskip-8mm
\begin{align*}
&=\langle (g^{(n-1)}_{2^{j-1}+1},o_{2^{n-1}}),\ldots,(g^{(n-1)}_{2^j},o_{2^{n-1}}),
        (o_{2^{n-1}},g^{(n-1)}_{2^{j-1}+1}),\ldots,(o_{2^{n-1}},g^{(n-1)}_{2^j}) \rangle\\
&=\langle (\mathcal{Z}^{(n-1)}_{2^{j-1}+1,2^j},o_{2^{n-1}}), (o_{2^{n-1}},\mathcal{Z}^{(n-1)}_{2^{j-1}+1,2^j})\rangle.
\end{align*}
Induction on $n+j$ completes the proof.
\end{proof}

\begin{lemma}\label{lem4}
Let $n,j\in\mathbb{N}$ and $1\leqslant j\leqslant n-2,$ $k=2^{n-j-1}-1.$ Then
$$
\mathcal{Z}^{(n)}_{2^j+2,2^{j+1}}=
 \{(z_1,o_k,z_1,o_k,\ldots,z_{2^j},o_k,z_{2^j},o_k)
 \mid z_1,\ldots,z_{2^j}\in\mathbb{Z}_2, z_1\oplus\ldots\oplus z_{2^j}=0\}.
$$
\end{lemma}

\begin{proof}
Indeed,
\begin{align*}
\mathcal{Z}^{(n)}_{2^j+2,2^{j+1}}&=\langle g^{(n)}_{2^j+2},\ldots,g^{(n)}_{2^{j+1}} \rangle=
\langle (g^{(n-1)}_{2^{j-1}+1},g^{(n-1)}_{2^{j-1}+1})\rangle \\
&\oplus\langle (g^{(n-1)}_{2^{j-1}+2},o_{2^{n-1}}),(g^{(n-1)}_{2^{j-1}+2},g^{(n-1)}_{2^{j-1}+2}),\ldots,
        (g^{(n-1)}_{2^j},o_{2^{n-1}}),(g^{(n-1)}_{2^j},g^{(n-1)}_{2^j}) \rangle\\
&=\langle (g^{(n-1)}_{2^{j-1}+1},g^{(n-1)}_{2^{j-1}+1}),
        (\mathcal{Z}^{(n-1)}_{2^{j-1}+2,2^j},o_{2^{n-1}}), (o_{2^{n-1}},\mathcal{Z}^{(n-1)}_{2^{j-1}+2,2^j})\rangle.
\end{align*}
Using relation (\ref{for3}) of Theorem~\ref{th6} below to determine the structure of the row $g^{(n-1)}_{2^{j-1}+1}$
and the induction hypothesis, we obtain
$$
\mathcal{Z}^{(n)}_{2^j+2,2^{j+1}}=\{(z,o_{2^{n-1}-1},z,o_{2^{n-1}-1})\mid z\in\mathbb{Z}_2\}
$$
$$
\oplus\left\{(z_1^{(j)},o_k,z_1^{(j)},o_k,\ldots,z_{2^j}^{(j)},o_k,z_{2^j}^{(j)},o_k)\mid
z_1^{(j)},\ldots,z_{2^j}^{(j)}\in\mathbb{Z}_2,
\bigoplus\limits_{i=1}^{2^{j-1}} z_i^{(j)}= \!\!\!\!
\bigoplus\limits_{i=2^{j-1}+1}^{2^j}\!\!\!\! z_i^{(j)}=0\right\}.
$$
Since
$$
\left(z_1^{(j-1)}\oplus z\oplus z_2^{(j-1)}\oplus\ldots\oplus z_{2^{j-1}}^{(j-1)}\right)
\oplus
\left(z_{2^{j-1}+1}^{(j-1)}\oplus z\oplus z_2^{(j-1)+2}\ldots\oplus z_{2^j}^{(j-1)}\right)=0,
$$
then
$$
\mathcal{Z}^{(n)}_{2^j+2,2^{j+1}}=
\{(\tilde{z}_1^{(j)}\!\!,o_k,\tilde{z}_1^{(j)}\!\!,o_k,\ldots,\tilde{z}_{2^j},o_k,\tilde{z}^{(j)}_{2^j},o_k)\mid
\tilde{z}_1^{(j)}\!\!,\ldots,\tilde{z}^{(j)}_{2^j}\in\mathbb{Z}_2,\ \tilde{z}_1^{(j)}\oplus\ldots\oplus \tilde{z}_{2^j}^{(j)}=0\}.
$$
Here $\tilde{z}_1^{(j)}=z_1^{(j)}+z,$ $\tilde{z}_{2^{j-1}+1}^{(j)}=z_{2^{j-1}+1}^{(j)}+z,$ and in the remaining cases
$\tilde{z}_i^{(j)}=z_i^{(j)}.$
\end{proof}

\textit{On the location of zeros and ones in the rows of $G_{2^n}$.}
To determine the structure of a fixed row of the matrix $G_{2^n},$ we define on the set of finite-length rows
the row doubling operation (denoted by $C$) and the operation of appending zeros on the right in a number equal to the length of
the original row (denoted by $A$). Thus, for any row $(a_1,\ldots,a_m)$ by definition
$$
C(a_1,\ldots,a_m)=(a_1,\ldots,a_m,a_1,\ldots,a_m),\quad A(a_1,\ldots,a_m)=(a_1,\ldots,a_m,0,\ldots,0).
$$

The following lemma easily follows from the definitions.

\begin{lemma}\label{lem5}
Let $m,m_1,\ldots,m_s\in\mathbb{N}$ and $a\in \mathbb{Z}_2^m.$ Then the vector $b=D_1^{m_1}\ldots D_s^{m_s}(a),$
where $D_j\in\{A,C\},$ $j=1,\ldots,s,$ has length $m2^{m_1+\cdots+m_s}$ and $w(b)=2^t w(a),$ where $t$ is the sum of
the exponents $m_j$ for which $D_j=C.$
\end{lemma}

\begin{theorem}\label{th6}
Let $n>m_1>\ldots>m_s>0$ be natural numbers. Then
\begin{equation}\label{for2}
g_{2^{m_1}+\cdots+2^{m_s}}^{(n)}=
C^{m_s} A^{m_{s-1}-m_s}C A^{m_{s-2}-m_{s-1}-1} C \ldots A^{m_1-m_2-1} C A^{n-m_1-1} (1),
\end{equation}
\begin{equation}\label{for3}
g_{2^{m_1}+\cdots+2^{m_s}+1}^{(n)}=A^{m_s} C A^{m_{s-1}-m_s-1} C \ldots
   A^{m_1-m_2-1} C A^{n-m_1-1} (1).
\end{equation}
\end{theorem}

Theorem~\ref{th6} is obtained by repeated application of the following Lemma~\ref{lem6}.

\begin{lemma}\label{lem6}
The following relations hold:

1) $\displaystyle{
g_{2^{m_1}+\cdots+2^{m_s}}^{(n)}=C^{m_s} g_{2^{m_1-m_s}+\cdots+2^{m_{s-1}-m_s}+1}^{(n-m_s)}}$

2) $\displaystyle{
g_{2^{m_1}+\cdots+2^{m_s}+1}^{(n)}=A^{m_s} C g_{2^{m_1-m_s-1}+\cdots+2^{m_{s-1}-m_s-1}+1}^{(n-m_s-1)}.}$
\end{lemma}

\begin{proof}
The first relation follows from the equality
$$
2^{m_1}+\cdots+2^{m_s}=2^{m_s}(2^{m_1-m_s}+\cdots+2^{m_{s-1}-m_s}+1).
$$

To verify the validity of the second relation, note that, after applying $m_s$ times
the operation of adding 1 and dividing by 2 to the number $2^{m_1}+\cdots+2^{m_s}$, and then dividing the result
by 2, we obtain the number $2^{m_1-m_s-1}+\cdots+2^{m_{s-1}-m_s-1}+1.$
\end{proof}

Note that if $m_{s-1}-m_s-1=0$ and $s>2,$ then relation 2) can be rewritten in the form

2$^\prime$) $\displaystyle{
g_{2^{m_1}+\cdots+2^{m_s}+1}^{(n)}=A^{m_s} C^2 g_{2^{m_1-m_s-2}+\cdots+2^{m_{s-1}-m_s-2}+1}^{(n-m_s-2)}.}$
\medskip

{\sc Example 3.}
Let $n\in \mathbb{N}.$ Then, if $m\in\{0,\ldots,n-1\},$ then
$$
g^{(n)}_{2^m+1}=A^m C A^{n-m-1}(1)=(1,o_{2^{n-m-1}-1},1,o_{2^n-2^{n-m-1}-1}),
$$
and, if $m\in\{1,\ldots,n-1\},$ then
$$
g^{(n)}_{2^m-1}=A^m C^{m-1} A^{n-m-1}(1)=(1,o_{2^{n-m}-1},\ldots,1,o_{2^{n-m}-1},o_{2^{n-1}}).
$$

\bigskip

\begin{flushleft}
{\bf\Large 3. On properties of polynomials under the radical sign}	
\end{flushleft}

\bigskip

Fix the code length $2^n,$ channel number $i$ and vector $z\in\mathcal{Z}_{i-1}^{(n)}.$ In the following
two lemmas we note the symmetry of the coefficients $f^{(j)}_{n,i,z}(k)$ and conditions under which they are equal to zero.

\begin{lemma}\label{lem7}
For any integer $k,$ $0\leqslant k\leqslant 2^n,$ the coefficients $f^{(j)}_{n,i,z}(k)$
satisfy the relations: $f^{(j)}_{n,i,z}(k)=f^{(j)}_{n,i,z}(2^n-k)$
\end{lemma}

\begin{proof}
The last row of the matrix $G_{2^n}$ consists only of ones, therefore the vector $e=(1,\ldots,1)$ lies
in $\mathcal{U}^{(n)}_{i+1}.$ Since for any $y\in\mathbb{Z}_2^{2^n}$ the equality
$\omega(y\oplus e)=2^n-\omega(y)$ holds, then
$$
f_{n,i,z}(2^n-k)=|\{\omega(u)=2^n-k \mid u\in z\oplus jg^{(n)}_i\oplus\mathcal{U}^{(n)}_{i+1}\}|=
$$
$$
             |\{\omega(u\oplus e))=k \mid u\in  z\oplus jg^{(n)}_i\oplus\mathcal{U}^{(n)}_{i+1}\}|=
						 |\{\omega(u')=k \mid u'\in  z\oplus jg^{(n)}_i\oplus\mathcal{U}^{(n)}_{i+1}\}|=f_{n,i,z}(k).
$$
\end{proof}

\begin{lemma}\label{lem8}
1) If the number $\omega(z)$ is even, then the coefficients $f^{(j)}_{n,i,z}(k)$ for odd $k$ are equal to zero.
2) If the number $\omega(z)$ is odd, then the coefficients $f^{(j)}_{n,i,z}(k)$ for even $k$ are equal to zero.
\end{lemma}

\begin{proof}
Follows from the fact that the number $\omega(z\oplus y)$ is even if and only if the numbers $\omega(z)$ and
$\omega(y)$ have the same parity, and the sets $jg^{(n)}_{i}\oplus\mathcal{U}^{(n)}_{i+1}$ consist
only of vectors with even Hamming weight.
\end{proof}

\bigskip

\begin{flushleft}
{\bf\Large 4. Formulas in terms of weights and recurrence formulas}	
\end{flushleft}

\bigskip

By analogy with the operations $C$ and $A$, we introduce on the set of finite-length rows the operations of duplicating each element
and appending one zero on the right, respectively:
\begin{equation*}
	\hat{C}(a_1, \ldots, a_m)=(a_1,a_1,  \ldots, a_m,a_m), \quad \hat{A}(a_1, \ldots, a_m)=(a_1,0, \ldots, a_m,0).
\end{equation*}

The following lemma shows that the first $2^{n-1}$ rows of the matrix $G_{2^n}$ can be obtained by adding zero columns
to the matrix $G_{2^{n-1}}$, and the last $2^{n-1}$ rows by duplicating columns in the matrix $G_{2^{n-1}}$.

\begin{lemma}\label{lem:GNrec}
	Let $n,m \in \mathbb{N}$, then the equalities
	\begin{equation*}
		g_{m}^{(n)}=\hat{A}g_{m}^{(n-1)}, \quad 1 \leqslant m \leqslant 2^{n-1}; \qquad  g_{m}^{(n)}=\hat{C}g_{m}^{(n-1)}, \quad 2^{n-1}+1 \leqslant m \leqslant 2^{n}
	\end{equation*}
	hold.
\end{lemma}

\begin{proof}
	The assertion of the lemma follows from Theorem \ref{th4} and the persymmetry (symmetry with respect to the anti-diagonal)
	of the matrix $G_{2^n}$, established in \cite[Theorem 4]{4}.
\end{proof}

Let us prove Theorem~\ref{th1}. By Lemma 2 the subspace $\mathcal{U}^{(n)}_{2^{n-1}+1}$ consists of all vectors of the form
$(u_1,u_1,\ldots,u_{2^{n-1}},u_{2^{n-1}}),$ where $u_1,\ldots,u_{2^{n-1}}\in\mathbb{Z}_2.$ Further, any vector $c$ of weight $k$
that is a linear combination of some number of the first $2^{n-1}$ rows of the matrix $G_{2^n},$ by Lemma~\ref{lem:GNrec}
splits into blocks of the form $1,0$ and $0,0$ (over two adjacent coordinates, odd and even); the number of blocks
$1,0$ equals $k,$ and the number of blocks $0,0$ equals $2^{n-1}-k.$ It is not hard to note that the set
$c\oplus\mathcal{U}^{(n)}_{2^{n-1}+1}$ decomposes into disjoint subsets of vectors of weights $k+2t,$
$t=0,1,\ldots,2^{n-1}-k;$ the number of vectors of weight $k+2t$ equals $2^k\binom{2^{n-1}-k}{t}.$ Hence, denoting by
$h^{(j)}_{n,i,z}(k)$ the number of vectors of weight $k$ in the set $z \oplus jg_{i}^{(n)} \oplus \mathcal{Z}_{i+1,2^{n-1}}^{(n)}$, we obtain
\begin{align*}
F^{(j)}_{n,i,z}(p)&=\sum_{u\in z\oplus jg^{(n)}_i\oplus\mathcal{Z}^{(n)}_{i+1,2^{n-1}}\oplus\mathcal{U}^{(n)}_{2^{n-1}+1}}
                  p^{\omega(u)}(1-p)^{2^{n}-\omega(u)}\\
&=\sum_{k=0}^{2^{n}} h^{(j)}_{n,i,z}(k)\cdot \sum_{t=0}^{2^{n-1}-k} 2^k\binom{2^{n-1}-k}{t} p^{k+2t}(1-p)^{2^{n}-k-2t}\\
&=\sum_{k=0}^{2^{n}} h^{(j)}_{n,i,z}(k) 2^k p^k(1-p)^k \sum_{t=0}^{2^{n-1}-k} \binom{2^{n-1}-k}{t} (p^2)^t((1-p)^2)^{2^{n-1}-k-t}.
\end{align*}
Having collapsed the second sum by the binomial theorem, we have
$$
F^{(j)}_{n,i,z}(p)=\sum_{k=0}^{2^{n}} h^{(j)}_{n,i,z}(k) 2^k p^k(1-p)^k (p^2+(1-p)^2)^{2^{n-1}-k}.
$$
Note that in view of Lemma \ref{lem:GNrec} the weight $k$ actually does not exceed $2^{n-1}$, and also set $q=2p(1-p)=2p-2p^2$, whence
$p^2+(1-p)^2=1-2p+2p^2=1-q.$

To complete the proof of the first equality of Theorem~\ref{th1}, it remains to show that
\begin{equation*}
h_{n,i,z}^{(j)}(k)=f_{n-1,i,z'}^{(j)}(k), \quad \hat{A}z'=z.
\end{equation*}
In view of Lemma \ref{lem:GNrec} for any $z' \in \mathcal{Z}_{i-1}^{(n-1)}$ the equalities
\begin{equation*}
	\hat{A}(z' \oplus jg_{i}^{(n-1)} \oplus \mathcal{U}_{i+1}^{(n-1)})=
	\hat{A}z' \oplus j\hat{A}g_{i}^{(n-1)} \oplus \hat{A}\mathcal{U}_{i+1}^{(n-1)}=z \oplus jg_{i}^{(n)} \oplus \mathcal{Z}_{i+1,2^{n-1}}^{(n)}
\end{equation*}
hold. Since the operation $\hat{A}$ does not change the weight of a vector, we obtain that the number of vectors of weight $k$ in the sets
\begin{equation*}
z \oplus jg_{i}^{(n)} \oplus \mathcal{Z}_{i+1,2^{n-1}}^{(n)} \quad
z' \oplus jg_{i}^{(n-1)} \oplus \mathcal{U}_{i+1}^{(n-1)}
\end{equation*}
coincides.

Let us proceed to the proof of the second equality of Theorem \ref{th1}.
Let $s \in \mathbb{N}$, $s \leqslant 2^{n-1}$. We prove that
$\mathcal{U}_{2s+1}^{(n)}=\mathcal{U}_{s+1}^{(n-1)} \times \mathcal{U}_{s+1}^{(n-1)}$.
From Theorem \ref{th4} the inclusion
$\mathcal{U}_{2s+1}^{(n)} \subseteq \mathcal{U}_{s+1}^{(n-1)} \times \mathcal{U}_{s+1}^{(n-1)}$ follows.
It remains to show that the cardinalities of the sets under consideration are equal. Indeed, the rows of the matrix
$G_{2^n}$ are linearly independent, therefore the space $\mathcal{U}_{2s+1}^{(n)}$ contains
$2^{2^{n}-2s}$ vectors and $|\mathcal{U}_{s+1}^{(n-1)} \times \mathcal{U}_{s+1}^{(n-1)}|=(2^{2^{n-1}-s})^2$.

Further, in view of Theorem \ref{th4} we have the inclusion
$\mathcal{Z}_{2s-1}^{(n)} \subseteq \mathcal{Z}_{s-1}^{(n-1)} \times \mathcal{Z}_{s-1}^{(n-1)}$
and the equality $g_{2s}^{(n)}=Cg_{s}^{(n-1)}$. Consequently,
\begin{equation*}
	z\oplus jg^{(n)}_{2s}\oplus\mathcal{U}^{(n)}_{2s+1}=
	(z' \oplus jg^{(n-1)}_s\oplus\mathcal{U}^{(n-1)}_{s+1}) \times (z'' \oplus jg^{(n-1)}_s\oplus\mathcal{U}^{(n-1)}_{s+1}),
\end{equation*}
where $z$ is the result of concatenating the vectors $z'$ and $z''$. Thus, the number of vectors of weight $k$
in the obtained Cartesian product equals the sum of products of the numbers of vectors of weight $k'$ in its first
factor and weight $k''$ in the second, where $k'+k''=k$.
\medskip

Let us prove Theorem~\ref{th2}. Case $s=1$:
\begin{equation}\label{lem:GNrecs=1}
Z\left(W_{2^n}^{(i)}[p]\right)=Z\left(W_{2^{n-1}}^{(i)}[2p-2p^2]\right)
\end{equation}
follows from the first equality of Theorem \ref{th1}:
\begin{equation*}
F^{(j)}_{n,i,z}(p)=F^{(j)}_{n-1,i,z'}(2p-2p^2),
\end{equation*}
where $\hat{A}z'=z$. It remains to note that in view of Lemma \ref{lem:GNrec}, if $z$ runs through all elements of the space
$\mathcal{Z}_{i-1}^{(n)}$, then $z'$ runs through all elements of $\mathcal{Z}_{i-1}^{(n-1)}$.

Now we prove the assertion of the theorem by induction on $s$. According to (\ref{lem:GNrecs=1}) we have
\begin{equation*}
W_{2^{n-s+1}}^{(i)}\left(q\right)=W_{2^{n-s}}^{(i)}\left(2q-2q^2\right), \qquad q=\frac{1}{2}\left(1-(1-2p)^{2^{s-1}}\right).
\end{equation*}
It remains to transform
\begin{align*}
2q-2q^2&=1-(1-2p)^{2^{s-1}}-\frac{1}{2}\left(1-(1-2p)^{2^{s-1}}\right)^2\\
&=1-(1-2p)^{2^{s-1}}-\frac{1}{2}+(1-2p)^{2^{s-1}}-\frac{1}{2}(1-2p)^{2^{s}}\\
&=\frac{1}{2}\left(1-(1-2p)^{2^{s}}\right).
\end{align*}
The theorem is proved.

\bigskip

\begin{flushleft}
{\bf\Large 5. Two series of short exact formulas}	
\end{flushleft}

\bigskip

Let $n,m \in \mathbb{N}$ and $n-1>m$.
According to Lemmas~2-4 the space $\mathcal{U}_{2^m+2}^{(n)}$ is the sum of the sets
\begin{align*}
&\{(z_{11},z_{11},z_{12},z_{12}, \ldots, z_{1,2^{n-1}},z_{1,2^{n-1}}) \mid z_{11}, \ldots, z_{1,2^{n-1}} \in \mathbb{Z}_2\},\\
&\{(z_{21},0,z_{21},0,z_{22},0,z_{22},0 \ldots, z_{1,2^{n-2}},0,z_{1,2^{n-2}},0) \mid z_{21}, \ldots, z_{2,2^{n-2}} \in \mathbb{Z}_2\},\\
&\cdots\\
&\{(z_{n-m-1,1},o_{2^{n-m-2}-1},z_{n-m-1,1},o_{2^{n-m-2}-1}, \ldots) \mid z_{n-m-1,1}, \ldots, z_{n-m-1,2^{m-1}} \in \mathbb{Z}_2\},\\
&\{(z_{n-m,1},o_{2^{n-m-1}-1},z_{n-m,1},o_{2^{n-m-1}-1}, \ldots) \mid z_{n-m,1} \oplus \cdots \oplus z_{n-m,2^{m}} =0\}.
\end{align*}
Note that the set $g_{2^m+1}^{(n)} \oplus \mathcal{U}_{2^m+2}^{(n)}$ can be represented as the same sum of sets,
where however $z_{n-m,1} \oplus \cdots \oplus z_{n-m,2^{m}} =1$. Denote
$\mathcal{U}_{2^m+2}^{(n)}$ and $g_{2^m+1}^{(n)} \oplus \mathcal{U}_{2^m+2}^{(n)}$ by $V_0$ and $V_1$, respectively.

Let $(v_{11}, \ldots, v_{1,2^{n-m}}, \ldots, v_{2^m1}, \ldots, v_{2^m,2^{n-m}})$ be an arbitrary vector
of the space $V_j$, $j=0,1$. Then for natural $i$ the following components are uniquely recovered:
\begin{align*}
&z_{1i}=v_{1,2i}, \ i \leqslant 2^{n-m-1};\\
&z_{2i}=z_{1,2i} \oplus v_{1,2^2i-1}=v_{1,2^2i} \oplus v_{1,2^2i-1}, \ i \leqslant 2^{n-m-2};\\
&z_{3i}=z_{2,2i} \oplus z_{1,2^2i-1}\oplus v_{1,2^3i-3}= v_{1,2^3i} \oplus v_{1,2^3i-1} \oplus v_{1,2^3i-2} \oplus v_{1,2^3i-3}, \ i \leqslant 2^{n-m-3};\\
&\cdots\\
&z_{n-m-1,i}=v_{1,2^{n-m-1}i} \oplus v_{1,2^{n-m-1}i-1} \oplus \cdots \oplus v_{1,2^{n-m-1}i-(2^{n-m-2}-1)}, \ i \leqslant 2;
\end{align*}
and $z_{n-m,1}$ is determined by two equalities:
\begin{align*}
&&z_{n-m,1}&=v_{11} \oplus z_{11} \oplus z_{21} \oplus \cdots \oplus z_{n-m-1,1}=v_{11} \oplus v_{12} \oplus \cdots \oplus v_{1,2^{n-m-1}}, \\
&&z_{n-m,1}&=v_{1,2^{n-m-1}+1} \oplus z_{1,2^{n-m-2}+1} \oplus z_{2,2^{n-m-3}+1} \oplus \cdots \oplus z_{n-m-1,2}\\
&& &=v_{1,2^{n-m-1}+1} \oplus v_{1,2^{n-m-1}+2} \oplus \cdots \oplus v_{1,2^{n-m}}.
\end{align*}
Hence, in the block $(v_{11}, \ldots, v_{1,2^{n-m}})$ zeros and ones can be arranged arbitrarily with the only condition
that the number of ones is even. The reasoning for other blocks is analogous.

Thus, for $n,m \in \mathbb{N}$, $n-1>m$ and $j \in \mathbb{Z}_2$, the space $V_j$ consists of vectors
\begin{equation*}
	(v_{11}, \ldots, v_{12^{n-m}}, \ldots, v_{2^m1}, \ldots, v_{2^m2^{n-m}})
\end{equation*}
over the field $\mathbb{Z}_2$ for which
the condition
\begin{equation*}
	v_{11} \oplus \cdots \oplus v_{1,2^{n-m-1}} \oplus \cdots \oplus v_{2^m1} \oplus \cdots \oplus v_{2^m,2^{n-m-1}} = j
\end{equation*}
holds and each block $(v_{k1}, \ldots, v_{k2^{n-m}})$, $k=1, \ldots, 2^m$, contains an even number of ones.

Let $t_1, \ldots, t_{2^m}  \in \{0, \ldots, 2^{n-m-1}\}$ and $f_1, \ldots, f_{2^m} \in \mathbb{Z}_2$. Denote by
\begin{equation*}
	V_j(t_1, \ldots, t_{2^m}; f_1, \ldots, f_{2^m})
\end{equation*}
the subset of $V_j$ containing the vectors whose each block $(v_{k1}, \ldots, v_{k2^{n-m}})$ contains exactly $2t_k$ ones and $v_{k1}=f_k$.

\begin{lemma}\label{lem1}
	Let $n,m\in\mathbb{N}$ and $j \in \mathbb{Z}_2.$ For any $t_1, \ldots, t_{2^m} \in \{0, \ldots, 2^{n-m-1}\}$,
	$f_1, \ldots,$ $f_{2^m} \in \mathbb{Z}_2$ the cardinality of the set $V_j(t_1, \ldots, t_{2^m}; f_1, \ldots, f_{2^m})$ equals
	\begin{equation*}
		\frac{1}{2}\bigg(\binom{2^{n-m}-1}{2t_1-f_1} \cdots \binom{2^{n-m}-1}{2t_{2^m}-f_{2^m}}+(-1)^{j+T}\binom{2^{n-m-1}-1}{t_1-f_1} \cdots \binom{2^{n-m-1}-1}{t_{2^m}-f_{2^m}}\bigg),
	\end{equation*}
	where $T=t_1+\cdots+t_{2^m}$.
\end{lemma}
\begin{proof}
	Let $M$ be the set of all vectors
	\begin{equation*}
		(v_{11}, \ldots, v_{12^{n-m}}, \ldots, v_{2^m1}, \ldots, v_{2^m2^{n-m}})
	\end{equation*}
	over $\mathbb{Z}_2$ with $2t_k$ ones in each block $(v_{k1}, \ldots, v_{k2^{n-m}})$ and $v_{k1}=f_k$, $k=1, \ldots, 2^m$. Divide $M$ into three subsets
	\begin{equation*}
		M=S \cup N_0 \cup N_1,
	\end{equation*}
	where $S$ contains all vectors whose blocks are symmetric (i.e. $v_{k1}=v_{k2^{n-m}}$, $v_{k2}=v_{k2^{n-m}-1}$, etc.),
	and $N_l$, $l=0,1$, includes all vectors in which there is at least one nonsymmetric block and
	$v_{11} \oplus \cdots \oplus v_{12^{n-m-1}} \oplus \cdots \oplus v_{2^m1} \oplus \cdots \oplus v_{2^m2^{n-m-1}} = l$.

We show that $|N_0|=|N_1|$ by mapping $N_0$ bijectively onto $N_1$. In an arbitrary vector $v \in N_0$ we begin to scan all
blocks from left to right until we find a nonsymmetric one. In the detected block, from the edges to the center, we scan pairs of components
until we find a pair violating symmetry, i.e. a pair $v_{ki} \neq v_{k,2^{n-m}-i+1}$ with the smallest possible $i$.
We exclude, however, $i=1$ from consideration (in a nonsymmetric block with an even number of ones there is always an even number of pairs,
i.e. more than one, violating symmetry). We interchange $v_{ki}$ and $v_{k,2^{n-m}-i+1}$.
Since the number of ones in the block remains the same, as does the first component $v_{k1}$, and the value of the sum
$v_{k1} \oplus \cdots \oplus v_{k2^{n-m-1}}$ changes to the opposite, the indicated procedure maps
$v \in N_0$ to a specific vector from $N_1$. It is not hard to see that the constructed mapping has an inverse:
application of the procedure to any vector from $N_1$ uniquely recovers its preimage from $N_0$.

	We obtain
	\begin{equation*}
		|M|=|S| + |N_0|  +| N_1|=|S|+2|N_0|,
	\end{equation*}
	hence
	\begin{align*}
		|N_0|&=|N_1|=\frac{1}{2}\left(|M|-|S|\right)=\\
		&=\frac{1}{2}\left(\binom{2^{n-m}-1}{2t_1-f_1} \cdots \binom{2^{n-m}-1}{2t_{2^m}-f_{2^m}}-\binom{2^{n-m-1}-1}{t_1-f_1} \cdots \binom{2^{n-m-1}-1}{t_{2^m}-f_{2^m}}\right).
	\end{align*}
	Since
	\begin{equation*}
		V_j(t_1, \ldots, t_{2^m}; f_1, \ldots, f_{2^m})=
		\begin{cases}
			N_j \cup S, \ \text{if $t_1 + \cdots + t_{2^m} \equiv j \pmod{2}$};\\
			N_j, \ \text{otherwise};
		\end{cases}
	\end{equation*}
	in the first case the cardinality $|V_j(t_1, \ldots, t_{2^m})|$ equals $|N_j|+|S|$,
	and in the second case it equals $|N_j|$.

	The lemma is proved.
\end{proof}

Let us prove the first of the equalities of Theorem~\ref{th3}. We have
	\begin{equation*}
		Z(W_{2^n}^{(2^m+1)}) = 2\sum_{z \in \mathcal{Z}}\sqrt{Q_0(z)Q_1(z)},
	\end{equation*}
	where according to Example 2
	\begin{equation*}
		\mathcal{Z}=
		\left\{ (z_1,o_{2^{n-m}-1},\ldots,z_{2^m},o_{2^{n-m}-1})\mid z_1,\ldots,z_{2^m}\in\mathbb{Z}_2\right\},
	\end{equation*}
and according to the reasoning at the beginning of the section
	\begin{equation*}
		Q_j(z)=\sum_{v \in V_j}p^{\omega(z\oplus v)}(1-p)^{2^n-\omega(z\oplus v)}.
	\end{equation*}
	We transform $Q_j(z)$:
	\begin{equation*}
		Q_j(z)=\sum_{f_1=0}^{1} \cdots \sum_{f_{2^m}=0}^{1}\sum_{t_1=0}^{2^{n-m-1}} \cdots \sum_{t_{2^m}=0}^{2^{n-m-1}}
		\sum_{v \in V_j(t_1, \ldots, t_{2^m}; f_1, \ldots, f_{2^m})}p^{\omega(z\oplus v)}(1-p)^{2^n-\omega(z\oplus v)},
	\end{equation*}
	where
	\begin{equation*}
		\omega(z \oplus v)=\omega(z)+\omega(v)-2(z,v)=\omega(z)+2t_1+ \cdots + 2t_{2^m} - 2z_1f_1 - \cdots - 2z_{2^m}f_{2^m}.
	\end{equation*}
Here and below the following notation is used:
\begin{equation*}
(a,b)=a_1b_1+ \cdots +a_kb_k, \quad (a,b,c)=a_1b_1c_1+ \cdots +a_kb_kc_k,
\end{equation*}
where $a=(a_1, \ldots, a_k)$, $b=(b_1, \ldots, b_k)$, $c=(c_1, \ldots, c_k)$.
Next we replace the summation over $v$ by the factor $| V_j(t_1, \ldots, t_{2^m}; f_1, \ldots, f_{2^m})|$ and apply Lemma \ref{lem1}.
	Since the summations over all variables $f_k$ and $t_k$ are independent, we obtain
	\begin{equation*}
		Q_j(z)=\frac{1}{2}p^{\omega(z)}(1-p)^{-\omega(z)}\left[\prod_{k=1}^{2^m}A(z_k)+(-1)^j\prod_{k=1}^{2^m}B(z_k)\right],
	\end{equation*}
	where
	\begin{align*}
		A(z_k)&=\sum_{f=0}^{1}\sum_{t=0}^{2^{n-m-1}}\binom{2^{n-m}-1}{2t-f}p^{2t-2z_kf}(1-p)^{2^{n-m}-2t+2z_kf},\\
		B(z_k)&=\sum_{f=0}^{1}\sum_{t=0}^{2^{n-m-1}}\binom{2^{n-m-1}-1}{t-f}p^{2t-2z_kf}(1-p)^{2^{n-m}-2t+2z_kf}.
	\end{align*}

	In the sum $A(z_k)$ we simplify separately the terms for $f=0$ and $f=1$. For $f=0$ we have
	\begin{align*}
		(1-p)&\sum_{t=0}^{2^{n-m-1}}\binom{2^{n-m}-1}{2t}p^{2t}(1-p)^{2^{n-m}-1-2t}\\
		&=(1-p)\frac{1}{2}\left((p+(1-p))^{2^{n-m}-1}+(-p+(1-p))^{2^{n-m}-1}\right)\\
		&=(1-p)\frac{1}{2}\left(1+(1-2p)^{2^{n-m}-1}\right).
	\end{align*}
	For $f=1$ we have
	\begin{align*}
		p^{-2z_k+1}(1-p)^{2z_k}&\sum_{t=0}^{2^{n-m-1}}\binom{2^{n-m}-1}{2t-1}p^{2t-1}(1-p)^{2^{n-m}-1-(2t-1)}\\
		&=p^{-2z_k+1}(1-p)^{2z_k}\frac{1}{2}\left((p+(1-p))^{2^{n-m}-1}-(-p+(1-p))^{2^{n-m}-1}\right)\\
		&=p^{-2z_k+1}(1-p)^{2z_k}\frac{1}{2}\left(1-(1-2p)^{2^{n-m}-1}\right).
	\end{align*}
	Thus we obtain
	\begin{equation*}
		A(z_k)=\frac{1}{2}\left[\left(1-p-p^{-2z_k+1}(1-p)^{2z_k}\right)(1-2p)^{2^{n-m}-1}+1-p+p^{-2z_k+1}(1-p)^{2z_k}\right],
	\end{equation*}
	whence
	\begin{equation*}
		A(0)=\frac{1}{2}\left(1+(1-2p)^{2^{n-m}}\right), \quad A(1)=\frac{1}{2}p^{-1}(1-p)\left(1-(1-2p)^{2^{n-m}}\right).
	\end{equation*}

	Next we transform the sum $B(z_k)$, simplifying separately the terms for $f=0$ and $f=1$. For $f=0$ we have
	\begin{align*}
		(1-p)^2&\sum_{t=0}^{2^{n-m-1}}\binom{2^{n-m-1}-1}{t}\left(-p^2\right)^t\left((1-p)^2\right)^{2^{n-m-1}-1-t}\\
		&=(1-p)^2\left(-p^2+(1-p)^2\right)^{2^{n-m-1}-1}\\
		&=(1-p)^2(1-2p)^{2^{n-m-1}-1}.
	\end{align*}
	For $f=1$ we have
	\begin{align*}
		-p^{-2z_k+2}(1-p)^{2z_k}&\sum_{t=0}^{2^{n-m-1}}\binom{2^{n-m-1}-1}{t-1}\left(-p^2\right)^{t-1}\left((1-p)^2\right)^{2^{n-m-1}-1-(t-1)}\\
		&=-p^{-2z_k+2}(1-p)^{2z_k}\left(-p^2+(1-p)^2\right)^{2^{n-m-1}-1}\\
		&=-p^{-2z_k+2}(1-p)^{2z_k}(1-2p)^{2^{n-m-1}-1}.
	\end{align*}

	Thus we obtain
	\begin{equation*}
		B(z_k)=\left((1-p)^2-p^{-2z_k+2}(1-p)^{2z_k}\right)(1-2p)^{2^{n-m-1}-1},
	\end{equation*}
	whence
	\begin{equation*}
		B(0)=(1-2p)^{2^{n-m-1}}, \quad B(1)=0.
	\end{equation*}

	Suppose that $\omega(z)=k$, then
	\begin{equation*}
		Q_j(z)=\frac{1}{2}p^{k}(1-p)^{-k}\left[A(1)^kA(0)^{2^m-k}+(-1)^jB(1)^kB(0)^{2^m-k}\right],
	\end{equation*}
	consequently,
	\begin{align*}
		Z\Big(&W_{2^n}^{(2^m+1)}\Big)= \sum_{k=0}^{2^m}\binom{2^m}{k}p^k(1-p)^{-k}\sqrt{A(1)^{2k}A(0)^{2^{m+1}-2k}-B(1)^{2k}B(0)^{2^{m+1}-2k}}\\
		&=(1-p)^{-2^m}\sum_{k=1}^{2^m}\binom{2^m}{k}\left[pA(1)\right]^k\left[(1-p)A(0)\right]^{2^m-k}+\sqrt{A(0)^{2^{m+1}}-B(0)^{2^{m+1}}}\\
		&=(1-p)^{-2^m}\left(pA(1)+(1-p)A(0)\right)^{2^m}-A(0)^{2^m}+\sqrt{A(0)^{2^{m+1}}-B(0)^{2^{m+1}}}\\
		&=1-A(0)^{2^m}+\sqrt{A(0)^{2^{m+1}}-B(0)^{2^{m+1}}}\\
		&=1 - \frac{1}{2^{2^m}}\left(1+(1-2p)^{2^{n-m}}\right)^{2^m}+
		\sqrt{\frac{1}{2^{2^{m+1}}}\left(1+(1-2p)^{2^{n-m}}\right)^{2^{m+1}}-(1-2p)^{2^n}}.
	\end{align*}
Denoting the last expression by $E_{n,m}[p]$, we obtain the equality
\begin{equation*}
Z\left(W_{2^n}^{(2^m+1)}[p]\right)=E_{n,m}[p]
\end{equation*}
for $n-1>m$ and any $p$. It remains to show that it is also valid for $m=n-1$. According to Corollary \ref{cor2} we have
\begin{equation*}
Z\left(W_{2^n}^{(2^{n-1}+1)}[p]\right)=Z\left(W_{2^{n+1}}^{(2^{n-1}+1)}\left[\frac12(1-\sqrt{1-2p})\right]\right)=
E_{n+1,n-1}\left[\frac12(1-\sqrt{1-2p})\right].
\end{equation*}
We note that the last expression coincides with $E_{n,n-1}[p]$, since replacing $p$ by $\frac12(1-\sqrt{1-2p})$ and
$n$ by $n+1$ in the expression $(1-2p)^{2^n}$ leaves it unchanged.

Let us prove the second equality of the theorem. Let $n-1>m$. We have
	\begin{equation*}
		Z(W_{2^n}^{(2^m-1)}) = 2\sum_{z \in \mathcal{Z}}\sqrt{Q_0(z)Q_1(z)},
	\end{equation*}
	where according to Example 1 the space $\mathcal{Z}$ consists of vectors over $\mathbb{Z}_2$ of the form
	\begin{equation*}
	 (z_1,o_{2^{n-m}-1},\ldots,z_{2^{m-1}-1},o_{2^{n-m+1}-1},
		z_{2^{m-1}+1},o_{2^{n-m}-1},\ldots,z_{2^{m}-1},o_{2^{n-m+1}-1}),
	\end{equation*}
and according to the reasoning at the beginning of the section and Example 3
	\begin{gather*}
		Q_c(z)=\sum_{u \in U}p^{\omega(z\oplus u\oplus ca)}(1-p)^{2^n-\omega(z\oplus u \oplus ca)},
	\end{gather*}
	$U=\mathcal{U}_{2^m}^{(n)}=\hat{U} \oplus \langle b \rangle$,
	the vector $a$ consists of $2^m$ blocks $(1,0,\ldots,0)$ of length $2^{n-m}$, and in the vector $b$ the first $2^{n-1}$ blocks
	have the form $(1,0,\ldots,0)$, the remaining components of the vector are zero, the set $\hat{U}=V_0 \cup V_1$,
	since $\hat{U}=\mathcal{U}_{2^m+1}^{(n)}=\mathcal{U}_{2^m+2}^{(n)} \cup \left(g_{2^m+1}^{(n)} \oplus \mathcal{U}_{2^m+2}^{(n)}\right)$.

	Let $t_1, \ldots, t_{2^m}  \in \{0, \ldots, 2^{n-m-1}\}$ and $f_1, \ldots, f_{2^m} \in \mathbb{Z}_2$. Set
	\begin{equation*}
		\hat{U}(t_1, \ldots, t_{2^m}; f_1, \ldots, f_{2^m})=
		V_0(t_1, \ldots, t_{2^m}; f_1, \ldots, f_{2^m}) \cup V_1(t_1, \ldots, t_{2^m}; f_1, \ldots, f_{2^m}).
	\end{equation*}
	Consider an arbitrary vector $u=\hat{u}\oplus b$, where $\hat{u} \in \hat{U}(t_1, \ldots, t_{2^m}; f_1, \ldots, f_{2^m})$
	and calculate $\omega(z \oplus u)=\omega(z \oplus \hat{u} \oplus \lambda b)$, $\lambda=0,1$.
	For $\lambda=0$ we have
	\begin{equation*}
		\omega(z \oplus \hat{u})=\omega(z)+\omega(\hat{u})-2(z,\hat{u})=\omega(z) + 2t_1 + \cdots + 2t_{2^m} -2z_1f_1 - \cdots -2z_{2^m}f_{2^m}.
	\end{equation*}
	For $\lambda=1$ we have
	\begin{align*}
		\omega(z \oplus \hat{u} \oplus b)&=\omega(z)+\omega(\hat{u})+\omega(b)-2(z,\hat{u})-2(z,b)-2(\hat{u},b)+4(z,\hat{u},b)\\
		&=\omega(z)+2t_1 + \cdots + 2t_{2^m} + 2^m -2(z,\hat{u}) - 2\omega(z) - 2(\hat{u},b) + 4(z,\hat{u})\\
		&=-\omega(z)+2t_1 + \cdots + 2t_{2^m} + 2^m +2(z_1-1)f_1 + \cdots + 2(z_{2^m}-1)f_{2^m}.
	\end{align*}

	Next we calculate $\omega(z \oplus u \oplus a)=\omega(z \oplus \hat{u} \oplus \lambda b \oplus a)$, $\lambda=0,1$. We will use the following notation:
\begin{align*}
&\omega_1(a)=a_1+\cdots+a_k, \quad &&\omega_2(a)=a_{k+1}+\cdots+a_{2k},\\
&(a,b)_1=a_1b_1+ \cdots +a_kb_k, \quad
&&(a,b)_2=a_{k+1}b_{k+1}+ \cdots +a_{2k}b_{2k},\\
&(a,b,c)_1=a_1b_1c_1+ \cdots +a_kb_kc_k, \quad
&&(a,b,c)_2=a_{k+1}b_{k+1}c_{k+1}+ \cdots +a_{2k}b_{2k}c_{2k},
\end{align*}
where $a=(a_1, \ldots, a_{2k})$, $b=(b_1, \ldots, b_{2k})$, $c=(c_1, \ldots, c_{2k})$.

	For $\lambda=0$ we have
	\begin{align*}
		\omega(z \oplus \hat{u} \oplus a)&=\omega(z)+\omega(\hat{u})+\omega(a)-2(z,\hat{u})-2(z,a)-2(\hat{u},a)+4(z,\hat{u},a)\\
		&=\omega(z)+2t_1 + \cdots + 2t_{2^m} + 2^{m-1}-2(z,\hat{u})-2\omega_1(z)-2(\hat{u},a)+4(z,\hat{u})_1\\
		&=-\omega_1(z)+\omega_2(z)+2t_1 + \cdots + 2t_{2^m} + 2^{m-1}\\
		&+2(z_1-1)f_1+ \cdots + 2(z_{2^{m-1}}-1)f_{2^{m-1}}\\
		&-2z_{2^{m-1}+1}f_{2^{m-1}+1} - \cdots - 2z_{2^m}f_{2^m}.
	\end{align*}
	For $\lambda=1$ we have
	\begin{align*}
		\omega(z \oplus \hat{u} \oplus b \oplus a)&=\omega_1(z \oplus \hat{u} \oplus b \oplus a)+\omega_2(z \oplus \hat{u} \oplus b \oplus a)\\
		&=\omega_1(z \oplus \hat{u})+\omega_2(z \oplus \hat{u} \oplus (b \oplus a))\\
		&=\omega_1(z)+\omega_1(\hat{u})-2(z,\hat{u})_1 + \omega_2(z)+\omega_2(\hat{u})+\omega_2(b \oplus a)\\
		&-2(z,\hat{u})_2-2(z,b \oplus a)_2-2(\hat{u},b \oplus a)_2+4(z,\hat{u},b \oplus a)_2\\
		&=\omega_1(z)+\omega(\hat{u})-2(z,\hat{u})_1+\omega_2(z)+2^{m-1}\\
		&-2(z,\hat{u})_2-2\omega_2(z)-2\omega_2(\hat{u})+4(z,\hat{u})_2\\
		&=\omega_1(z)-\omega_2(z)+2t_1+\cdots+2t_{2^m}+2^{m-1}\\
		&-2z_1f_1 - \cdots - 2z_{2^{m-1}}f_{2^{m-1}}\\
		&+2(z_{2^{m-1}+1}-1)f_{2^{m-1}+1}+ \cdots +2(z_{2^m}-1)f_{2^m}.
	\end{align*}

	We transform the sums $Q_0(z)$ and $Q_1(z)$, respectively:
	\begin{align*}
		&\sum_{\hat{u} \in \hat{U}}p^{\omega(z \oplus \hat{u})}(1-p)^{2^n-\omega(z \oplus \hat{u})} +
		\sum_{\hat{u} \in \hat{U}}p^{\omega(z \oplus \hat{u} \oplus b)}(1-p)^{2^n-\omega(z \oplus \hat{u} \oplus b)}=S_1+S_2,\\
		&\sum_{\hat{u} \in \hat{U}}p^{\omega(z \oplus \hat{u}\oplus a)}(1-p)^{2^n-\omega(z \oplus \hat{u} \oplus a)} +
		\sum_{\hat{u} \in \hat{U}}p^{\omega(z \oplus \hat{u} \oplus b \oplus a)}(1-p)^{2^n-\omega(z \oplus \hat{u} \oplus b \oplus a)}=C_1+C_2.
	\end{align*}

	According to the expressions for the weights established above, we have
	\begin{align*}
		S_1&=\sum_{f_1=0}^{1} \cdots \sum_{f_{2^m}=0}^{1}\sum_{t_1=0}^{2^{n-m-1}} \cdots \sum_{t_{2^m}=0}^{2^{n-m-1}}
		\sum_{\hat{u} \in \hat{U}_c(t_1, \ldots, t_{2^m}; f_1, \ldots, f_{2^m})}p^{\omega(z\oplus \hat{u})}(1-p)^{2^n-\omega(z\oplus \hat{u})}\\
		&=p^{\omega(z)}(1-p)^{-\omega(z)}\prod_{k=1}^{2^m}\sum_{f=0}^{1}\sum_{t=0}^{2^{n-m-1}}\binom{2^{n-m}-1}{2t-f}p^{2t-2z_kf}(1-p)^{2^{n-m}-2t+2z_kf}\\
		&=p^{\omega(z)}(1-p)^{-\omega(z)}\prod_{k=1}^{2^m}A_1(z_k),
	\end{align*}
	where
	\begin{gather*}
		A_1(z_k)=\frac{1}{2}\left[(1-p)(1+(1-2p)^{2^{n-m}-1})+p^{-2z_k+1}(1-p)^{2z_k}(1-(1-2p)^{2^{n-m}-1})\right],\\
		A_1(0)=\frac{1}{2}(1+(1-2p)^{2^{n-m}}), \quad A_1(1)=\frac{1}{2}(1-p)p^{-1}(1-(1-2p)^{2^{n-m}}).
	\end{gather*}
	Further,
	\begin{align*}
		S_2&=\sum_{f_1=0}^{1} \cdots \sum_{f_{2^m}=0}^{1}\sum_{t_1=0}^{2^{n-m-1}} \cdots \sum_{t_{2^m}=0}^{2^{n-m-1}}
		\sum_{\hat{u} \in \hat{U}_c(t_1, \ldots, t_{2^m}; f_1, \ldots, f_{2^m})}p^{\omega(z\oplus \hat{u} \oplus b)}(1-p)^{N-\omega(z\oplus \hat{u} \oplus b)}\\
		&=p^{-\omega(z)+2^m}(1-p)^{\omega(z)-2^m}\prod_{k=1}^{2^m}A_2(z_k),
	\end{align*}
	where
	\begin{align*}
		A_2(z_k)&=\sum_{f=0}^{1}\sum_{t=0}^{2^{n-m-1}}\binom{2^{n-m}-1}{2t-f}p^{2t+2z_kf-2f}(1-p)^{2^{n-m}-2t-2z_kf+2f}\\
		&=\frac{1}{2}\left[(1-p)(1+(1-2p)^{2^{n-m}-1})+p^{2z_k-1}(1-p)^{-2z_k+2}(1-(1-2p)^{2^{n-m}-1})\right]
	\end{align*}
	and
	\begin{align*}
		A_2(0)&=\frac{1}{2}(1-p)p^{-1}(1-(1-2p)^{2^{n-m}})=A_1(1),\\ A_2(1)&=\frac{1}{2}(1+(1-2p)^{2^{n-m}})=A_1(0).
	\end{align*}

	Further, the sum $C_1$ equals
	\begin{align*}
		&\sum_{f_1=0}^{1} \cdots \sum_{f_{2^m}=0}^{1}\sum_{t_1=0}^{2^{n-m-1}} \cdots \sum_{t_{2^m}=0}^{2^{n-m-1}}
		\sum_{\hat{u} \in \hat{U}_c(t_1, \ldots, t_{2^m}; f_1, \ldots, f_{2^m})}p^{\omega(z\oplus \hat{u} \oplus a)}(1-p)^{2^n-\omega(z\oplus \hat{u} \oplus a)}\\
		&=p^{\omega_2(z)-\omega_1(z)+2^{m-1}}(1-p)^{-(\omega_2(z)-\omega_1(z)+2^{m-1})}\prod_{k=1}^{2^{m-1}}B_1(z_k)\prod_{k=2^{m-1}+1}^{2^{m}}B_2(z_k),\\
	\end{align*}
	where
	\begin{align*}
		B_1(z_k)&=\sum_{f=0}^{1}\sum_{t=0}^{2^{n-m-1}}\binom{2^{n-m}-1}{2t-f}p^{2t+2z_kf-2f}(1-p)^{2^{n-m}-2t-2z_kf+2f}=A_2(z_k),\\	B_2(z_k)&=
		\sum_{f=0}^{1}\sum_{t=0}^{2^{n-m-1}}\binom{2^{n-m}-1}{2t-f}p^{2t-2z_kf}(1-p)^{2^{n-m}-2t+2z_kf}=A_1(z_k).
	\end{align*}
	Hence,
	\begin{align*}
		C_1&=p^{\omega_2(z)-\omega_1(z)+2^{m-1}}(1-p)^{-(\omega_2(z)-\omega_1(z)+2^{m-1})}\\
		&\cdot A_2(1)^{\omega_1(z)}A_2(0)^{2^{m-1}-\omega_1(z)}A_1(1)^{\omega_2(z)}A_1(0)^{2^{m-1}-\omega_2(z)}\\
		&=p^{\omega_2(z)-\omega_1(z)+2^{m-1}}(1-p)^{-(\omega_2(z)-\omega_1(z)+2^{m-1})}\\
		&\cdot A_1(1)^{2^{m-1}-\omega_1(z)+\omega_2(z)}A_1(0)^{2^{m-1}-\omega_2(z)+\omega_1(z)}.
	\end{align*}
	Finally, the sum $C_2$ equals
	\begin{align*}
		&\sum_{f_1=0}^{1} \cdots \sum_{f_{2^m}=0}^{1}\sum_{t_1=0}^{2^{n-m-1}} \cdots \sum_{t_{2^m}=0}^{2^{n-m-1}}
		\sum_{\hat{u} \in \hat{U}_c(t_1, \ldots, t_{2^m}; f_1, \ldots, f_{2^m})}p^{\omega(z\oplus \hat{u} \oplus b \oplus a)}(1-p)^{2^n-\omega(z\oplus \hat{u} \oplus b \oplus a)}\\
		&=p^{\omega_1(z)-\omega_2(z)+2^{m-1}}(1-p)^{-(\omega_1(z)-\omega_2(z)+2^{m-1})}\prod_{k=1}^{2^{m-1}}D_1(z_k)\prod_{k=2^{m-1}+1}^{2^{m}}D_2(z_k),\\
	\end{align*}
	where
	\begin{align*}
		D_1(z_k)&=\sum_{f=0}^{1}\sum_{t=0}^{2^{n-m-1}}\binom{2^{n-m}-1}{2t-f}p^{2t-2z_kf}(1-p)^{2^{n-m}-2t+2z_kf}=A_1(z_k),\\
		D_2(z_k)&=\sum_{f=0}^{1}\sum_{t=0}^{2^{n-m-1}}\binom{2^{n-m}-1}{2t-f}p^{2t+2z_kf-2f}(1-p)^{2^{n-m}-2t-2z_kf+2f}=A_2(z_k).
	\end{align*}
	Having transformed the sum $C_2$ similarly to the sum $C_1$, we obtain
	\begin{align*}
		C_2&=p^{\omega_2(z)-\omega_1(z)+2^{m-1}}(1-p)^{-(\omega_2(z)-\omega_1(z)+2^{m-1})}\\
		&\cdot A_1(1)^{2^{m-1}-\omega_2(z)+\omega_1(z)}A_1(0)^{2^{m-1}-\omega_1(z)+\omega_2(z)}.
	\end{align*}

Setting $A=\frac{1}{2}(1+(1-2p)^{2^{n-m}})$ and $B=\frac{1}{2}(1-(1-2p)^{2^{n-m}})$, we have
\begin{align*}
	Z(W_{2^n}^{(2^m-1)})= 2\sum_{z \in \mathcal{Z}}\sqrt{Q_0(z)Q_1(z)},
\end{align*}
where $Q_0(z)=S_1+S_2$ and $Q_1(z)=C_1+C_2$ equal, respectively,
\begin{gather*}
	B^{\omega(z)}A^{2^m-\omega(z)} + A^{\omega(z)}B^{2^m-\omega(z)},\\
	B^{2^{m-1}-\omega_1(z)+\omega_2(z)}A^{2^{m-1}-\omega_2(z)+\omega_1(z)} +B^{2^{m-1}-\omega_2(z)+\omega_1(z)}A^{2^{m-1}-\omega_1(z)+\omega_2(z)}.
\end{gather*}
Since the terms in the sum over $z$ depend only on $\omega_1(z)$ and $\omega_2(z)$, we obtain
\begin{gather*}
	Z\left(W_{2^n}^{(2^m-1)}\right)=2
	{\sum\limits_{i,j=0}^{2^{m-1}-1}} \binom{2^{m-1}-1}{i} \binom{2^{m-1}-1}{j}\sqrt{S(i,j)},
\end{gather*}
where $S(i,j)$ is the product of two expressions:
\begin{equation*}
	\left[B^{i+j}A^{2^m-i-j} + A^{i+j}B^{2^m-i-j}\right] \cdot
	\left[ B^{2^{m-1}-i+j}A^{2^{m-1}-j+i} +B^{2^{m-1}-j+i}A^{2^{m-1}-i+j}\right].
\end{equation*}
Next we expand the brackets, take $(AB)^{2^{m-1}}$ outside the radical sign, and note that $B=1-A$, thereby
obtaining the desired formula. Denote the expression on the right-hand side of this formula by $E_{n,m}[p]$. The equality
\begin{equation*}
	Z\left(W_{2^n}^{(2^m-1)}[p]\right)=E_{n,m}[p]
\end{equation*}
is proved for $n-1>m$ and any $p$. It remains to show that it is valid for $m=n-1$ and $m=n$. According to Corollary \ref{cor2} we have
\begin{equation*}
	Z\left(W_{2^n}^{(2^{n-1}-1)}[p]\right)=Z\left(W_{2^{n+1}}^{(2^{n-1}+1)}\left[\frac12(1-\sqrt{1-2p})\right]\right)=
	E_{n+1,n-1}\left[\frac12(1-\sqrt{1-2p})\right].
\end{equation*}
We note that the last expression coincides with $E_{n,n-1}[p]$, since replacing $p$ by $\frac12(1-\sqrt{1-2p})$ and $n$
by $n+1$ in the expression $(1-2p)^{2^n}$ leaves it unchanged.
Further, based on Corollary \ref{cor2} and the considered case $m=n-1$, the equality
\begin{equation*}
	Z\left(W_{2^n}^{(2^{n}-1)}[p]\right)=E_{n,n}[p].
\end{equation*}
is proved analogously.
The theorem is proved.

$\,$

$\,$

\end{document}